\documentclass[10pt,conference]{IEEEtran}
\IEEEoverridecommandlockouts
\usepackage{cite}
\usepackage{amsmath,amssymb,amsfonts}
\usepackage{algorithmic}
\usepackage{graphicx}
\usepackage{textcomp}
\usepackage{xcolor}
\usepackage{multirow}
\usepackage{booktabs}
\usepackage[most]{tcolorbox}
\usepackage{url}
\usepackage{hyperref}
\usepackage{xcolor}
\def\BibTeX{{\rm B\kern-.05em{\sc i\kern-.025em b}\kern-.08em
    T\kern-.1667em\lower.7ex\hbox{E}\kern-.125emX}}

\newtcolorbox{mybox}{
    colback=gray!10,      % 背景颜色（10% 的灰色）
    colframe=black,       % 边框颜色
    arc=5pt,              % 圆角幅度
    boxrule=0.8pt,        % 边框线条粗细
    left=5pt,             % 文字距离左边框距离
    right=5pt,            % 文字距离右边框距离
    top=5pt,              % 文字距离顶端距离
    bottom=5pt,           % 文字距离底端距离
    fontupper=\itshape,   % 设置内部文字为斜体
}

\begin{document}

% ====================
% 论文标题与匿名作者区块
% ====================
\title{VERA: Verified Evidence Retrieval and Alignment for RAG-based Vulnerability Detection
\thanks{This work was supported in part by the Jinan Science
and Technology Plan Project under the ``Open Competition''
Implementation Scheme (Project No. 202527026), entitled
``MCP-Based Multi-Agent Collaborative Project Management
Platform for the IT Consulting Service Industry,'' and in
part by the National Natural Science Foundation of China
(NSFC) under Grant No. 61602286.}
}

% \author{
% \IEEEauthorblockN{Anonymous Author(s)}
% %\IEEEauthorblockA{\textit{Anonymous Affiliation} \\
% %City, Country \\
% %anonymous@email.com}
% }

\IEEEoverridecommandlockouts

\author{
    \IEEEauthorblockN{
        Jingdong Zhang\textsuperscript{1,\dag},
        Zengguan Tian\textsuperscript{1,\dag},
        Ruyun Wang\textsuperscript{2},
        Yu Yu\textsuperscript{3},
        Hongyu Zhang\textsuperscript{3},
        Chen Lyu\textsuperscript{1,*}
    }

    \IEEEauthorblockA{
        \textsuperscript{1}Shandong Normal University, Jinan, China\\
        2024317123@stu.sdnu.edu.cn, 2024217041@stu.sdnu.edu.cn,\\
        lvchen@sdnu.edu.cn
    }

    \IEEEauthorblockA{
        \textsuperscript{2}Institute of Information Engineering,
        Chinese Academy of Sciences, Beijing, China\\
        wangruyun@iie.ac.cn
    }

    \IEEEauthorblockA{
        \textsuperscript{3}Chongqing University, Chongqing, China\\
        yuyu@stu.cqu.edu.cn, hyzhang@cqu.edu.cn
    }

    \thanks{\textsuperscript{\dag}Equal contribution.}
    \thanks{\textsuperscript{*}Corresponding author: Chen Lyu.}
}

\maketitle

% ====================
% 摘要与关键字
% ====================
\begin{abstract}
Large language models (LLMs) have shown strong promise for automated vulnerability detection, but Retrieval-Augmented Generation (RAG)-based detectors remain unreliable under deployment-oriented settings. The bottleneck is often not the amount of retrieved context, but an \emph{evidence mismatch}: existing pipelines retrieve entire functions or coarse code chunks by lexical overlap or generic code similarity, thereby mixing the few statements that determine a vulnerability with irrelevant logic. Such contexts may look similar to the query while providing little utility for the final decision. We propose \textbf{VERA} (\emph{Verified Evidence Retrieval and Alignment}), an evidence-aligned RAG framework for vulnerability detection. VERA (1) constructs a knowledge base of path-validated vulnerability evidence slices by combining vulnerable code, fixing patches, and program structure, (2) trains a dedicated retriever with classifier-conditioned soft usefulness labels so that retrieval is optimized for decision utility rather than generic code similarity, and (3) separates retriever learning from classifier adaptation through disjoint data roles and fresh classifier reconstruction to reduce confirmation bias and co-adaptation. On PrimeVul and the external SVEN dataset, VERA achieves the best F1 in the main comparison, reaching 0.8048 and 0.6946, respectively, and outperforming the strongest non-VERA baseline by 5.24 and 4.68 F1 points. On the additional DiverseVul held-out set, VERA reaches an F1 of 0.7059 with Qwen-7B, improving over adaptation without retrieval by 8.34 F1 points. In zero-shot RAG, VERA-Retriever improves PrimeVul precision by 25.75 percentage points and raises F1 from 0.4226 to 0.6590 over Vul-RAG. Ablation studies further show that verified evidence construction, usefulness-aligned retrieval, and fresh classifier reconstruction provide complementary gains. These results suggest that RAG for vulnerability detection should prioritize verifiable, decision-relevant historical evidence over larger but less targeted retrieved context.

% \hy{I feel it is a bit strong here, RAG does not simply inject noise..} \jd{Agreed. We have revised the wording to a more neutral version, emphasizing ‘priority’ and ‘retrieval target’ rather than stating that RAG merely injects noise.}.

% \hy{are these results good or bad} \jd{agree,We have added the relative improvement over the strongest baseline.}
\end{abstract}


% ====================
% 正文部分
% ====================
\section{Introduction}

Automated vulnerability detection is central to software quality assurance and supply-chain security. Despite rapid advances in code pre-trained models and large language models (LLMs), reliable deployment remains difficult~\cite{ding2024vulnerability,chakraborty2021deep,ullah2023can}. Under evaluation settings that more faithfully reflect real-world security auditing, current detectors still exhibit high false-positive rates, limited overall accuracy, and weak generalization to unseen projects and vulnerability types, making manual triage costly and deployment unreliable. In practice, function-level end-to-end classifiers often overfit superficial patterns, while LLMs that directly judge raw code struggle to transfer consistently across distributions~\cite{wen2025boosting}. What remains missing is a principled mechanism for turning historical vulnerability artifacts into decision-supporting evidence at inference time.

Retrieval-Augmented Generation (RAG) appears to offer such a mechanism~\cite{lewis2020retrieval,tan2026deepdesc}. In principle, a detector can consult past vulnerable instances, fixes, or related evidence when analyzing a new function~\cite{du2024vul}. However, the gains of existing RAG-based vulnerability detectors are far from stable~\cite{li2024iris,gnieciak2025large,tao2024llm,saju2025empirical}. A key reason is that their retrieval units are usually too coarse-grained. Many approaches index entire functions, fixed-length blocks, or only lightly filtered raw snippets~\cite{du2024vul,saju2025empirical}. For real vulnerable functions, these units often entangle a small amount of vulnerability-relevant code with large amounts of initialization, logging, error handling, and business control logic. Consequently, the retrieved context is often \emph{mixed context} rather than \emph{usable evidence}.

This exposes a more fundamental question: \emph{what should a vulnerability-oriented RAG retriever optimize for?} Existing retrievers are commonly optimized for lexical matching or generic code similarity~\cite{karpukhin2020dense,feng2020codebert}. However, similarity is not evidence. In vulnerability detection, two fragments can look highly similar while differing in the few statements that determine exploitability~\cite{li2021sysevr}; conversely, useful historical evidence may share the same failure mechanism without sharing surface form~\cite{lin2025large}. We therefore define the desired retrieval target as \emph{decision utility}: %\hy{is the term "decision utility" better?}: 
the contribution of a retrieved evidence slice to the downstream model’s correct vulnerability decision for a given query. Stage~2 operationalizes this notion with classifier-conditioned usefulness scores. Our central claim is that RAG for vulnerability detection should be optimized for decision utility rather than generic code similarity. %\hy{generic code similarity?}.
%\hy{ok, perhaps can briefly explain the new term}
 % \hy{can use a different word for 'thesis', such as idea, claim, etc} \jd{Agreed. We have now unified the wording to ‘central claim’.}

Building such a system raises three technical challenges.
% \hy{see there is a better word} \jd{Agreed.}

\noindent\textbf{Challenge 1: Verifiable evidence construction.}
Historical vulnerable functions are not directly suitable as retrieval units. We need compact evidence slices from vulnerable code, fixes, and program structure, while preserving the trigger logic and dependency paths necessary for vulnerability reasoning.

\noindent\textbf{Challenge 2: Retrieval-objective alignment.}
Fine-grained query--evidence annotations are unavailable, so the retriever cannot be trained with manual usefulness labels. Instead, usefulness must be inferred indirectly from whether the candidate evidence helps the downstream model make a correct vulnerability decision.

\noindent\textbf{Challenge 3: Bias control in multi-stage optimization.}
If the retriever and classifier are optimized on the same data and retrieval distribution, they can reinforce shared errors, leading to confirmation bias and co-adaptation.

To address these challenges, we propose \textbf{VERA} (\emph{Verified Evidence Retrieval and Alignment}), an evidence-aligned RAG framework for vulnerability detection when historical vulnerable artifacts are available. VERA first constructs a knowledge base of path-validated vulnerability evidence slices by jointly leveraging vulnerable code, fixing patches, and program structure. It then derives classifier-conditioned soft usefulness labels over candidate slices and trains a dedicated retriever to rank evidence by decision utility rather than lexical or generic semantic similarity. Finally, VERA decouples retriever learning from final classifier adaptation through data disjointness and fresh classifier reconstruction, thereby reducing bias accumulation during collaborative optimization. \emph{In short, VERA does not simply feed the model more code; it retrieves better evidence.}
% \hy{can simply say "it retrieves better evidence"?}

We evaluate VERA on PrimeVul~\cite{ding2024vulnerability}, DiverseVul~\cite{chen2023diversevul}, and the external SVEN dataset~\cite{he2023large}. On PrimeVul and SVEN, VERA achieves the best F1 in the main comparison, reaching 0.8048 and 0.6946, respectively, and outperforming the strongest non-VERA baseline by 5.24 and 4.68 F1 points. On the additional DiverseVul held-out set, the Qwen-7B VERA variant reaches an F1 of 0.7059, improving over adaptation without retrieval by 8.34 F1 points. In the zero-shot RAG setting, VERA-Retriever improves PrimeVul precision by 25.75 points and raises F1 from 0.4226 to 0.6590 over Vul-RAG. Ablation studies further show that evidence construction, usefulness-aligned retrieval, and fresh classifier reconstruction provide complementary gains. Moreover, a lightweight 0.6B retriever transfers these gains across code LLM backbones of different sizes and architectures, suggesting that the improvement stems from better evidence rather than from any particular downstream model.
% \hy{are these F1 values better than baselines?}  \jd{agree,We have added the relative improvement over the strongest baseline.}

Overall, VERA frames vulnerability-oriented RAG as an evidence selection problem rather than a nearest-neighbor code search problem. Its three stages follow this framing: Stage 1 builds compact evidence slices, Stage 2 trains the retriever to select slices that help the vulnerability decision, and Stage 3 adapts the classifier under the updated retrieval distribution. The main contributions of this paper are as follows:

\begin{itemize}
\item \textbf{Verified evidence construction.} We design a slicing mechanism that integrates vulnerable code, fixing patches, and program structure to build a higher-purity knowledge base of path-validated vulnerability evidence.
\item \textbf{Usefulness-aligned retriever training.} We introduce classifier-conditioned soft supervision that shifts retrieval from generic code similarity matching to evidence usefulness for the final vulnerability decision.
\item \textbf{Decoupled multi-stage optimization.} Our protocol uses data disjointness and fresh classifier reconstruction, and we validate its effectiveness across multiple benchmarks, an external test dataset, and code LLM backbones.
\end{itemize}

\section{Motivation}

\begin{figure*}[t]
    \centering
    \includegraphics[width=\textwidth]{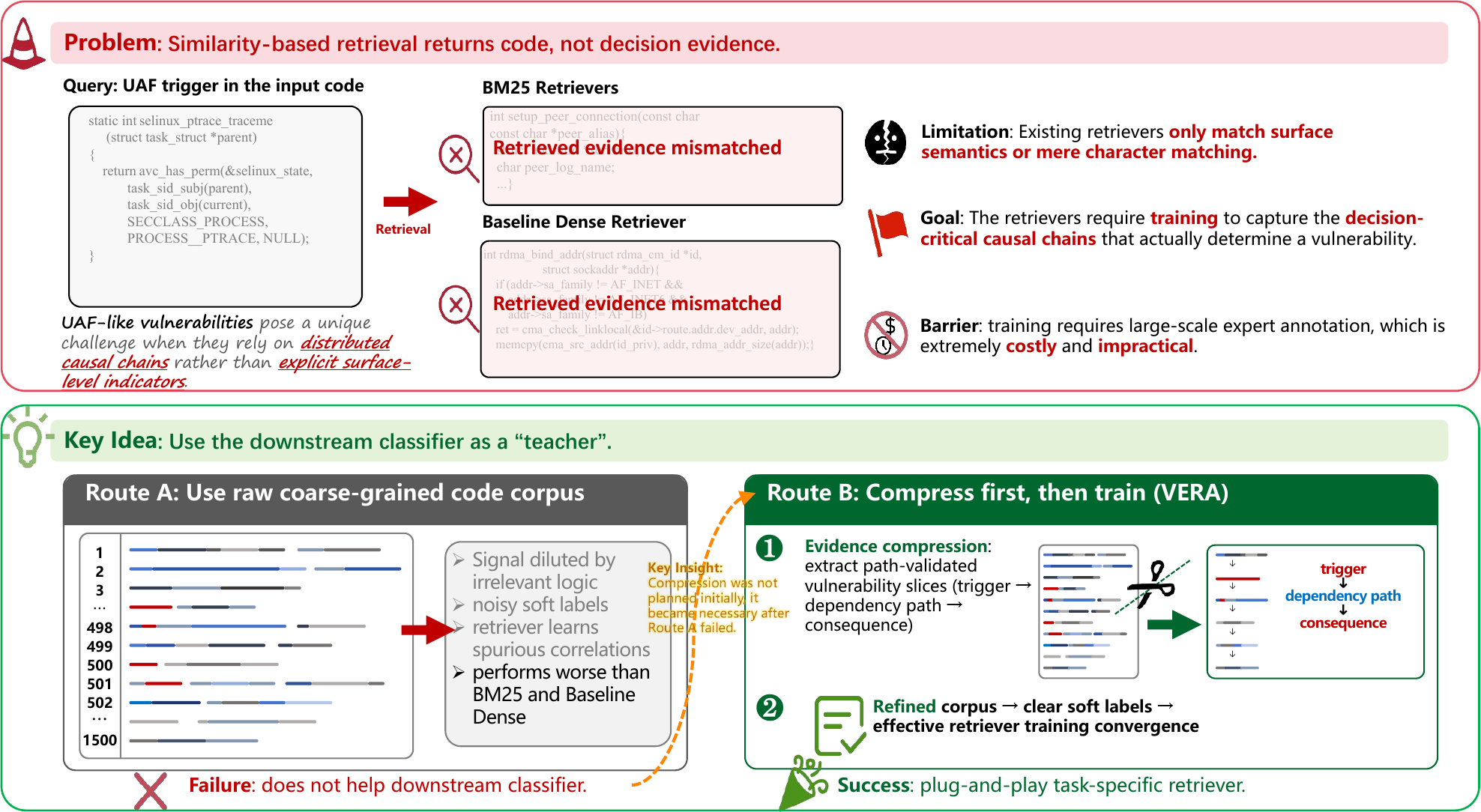}
    \caption{
Motivating failure case for vulnerability-oriented retrieval. The UAF query is determined by a distributed lifetime-violation path, not by isolated surface tokens. Conventional BM25 and generic dense retrievers can return plausible but mismatched snippets because they optimize lexical or broad semantic similarity. VERA addresses this mismatch by first constructing path-validated evidence slices and then using a downstream classifier as a teacher to train the retriever toward decision usefulness.
}
    % \hy{I feel that the drawing of part (a) could be improved.} \jd{Agreed. We will redesign Figure 1(a)}
    \label{fig:motivation}
\end{figure*}

Figure~\ref{fig:motivation} illustrates the central failure that motivates VERA: for vulnerability detection, a retrieved snippet is useful only if it preserves the code path that makes the query vulnerable. A conventional retriever may return code that shares tokens, APIs, or broad semantics with the query, but such similarity does not necessarily explain whether the queried function is vulnerable. The key question is therefore not whether RAG can expose the model to more historical code, but whether retrieval can surface evidence that preserves the trigger, dependence path, and consequence pattern needed for the current decision.

\subsection{A Motivating Example}

The query in Figure~\ref{fig:motivation} contains a Use-After-Free (UAF) bug. The decisive signal is not an isolated token, API name, or coarse control structure. It is a lifetime-violation chain: a pointer or object reference survives across contexts, the referenced object may become invalid, and a later access may consume stale state. A useful historical case should therefore preserve this trigger-bearing dependence path. Merely retrieving code from the same broad vulnerability category, or code that looks syntactically close, is insufficient.

The upper part of Figure~\ref{fig:motivation} shows why standard retrieval objectives miss this target. BM25 follows lexical overlap, while a generic dense retriever follows broad representation-level similarity. Both can return plausible-looking snippets, but neither is guaranteed to retain the lifetime transition that explains the UAF consequence. The failure is not that these retrievers are weak at matching similarity; it is that similarity is the wrong matching target. Vulnerability-oriented RAG needs evidence that helps decide exploitability, not code that merely resembles the query.

\noindent\textbf{Observation 1: Coarse retrieval units corrupt both context and supervision.}
The problem is not code length by itself. A long function can be useful if it preserves the relevant vulnerability path, and a short snippet can still be misleading if it is selected by superficial overlap. The deeper issue is low evidence density: raw functions and coarse chunks mix a few vulnerability-determining statements with initialization, logging, error handling, and unrelated business logic. When such units are retrieved, the classifier receives mixed evidence. When the same units are used to train a retriever with classifier feedback, the teacher signal also becomes noisy, because the classifier may reward surrounding non-causal code rather than the trigger-bearing path.

\noindent\textbf{Observation 2: Evidence compression is necessary, but not sufficient.}
The lower part of Figure~\ref{fig:motivation} contrasts two training routes. A naive route trains the retriever directly on raw coarse-grained code. Because candidate evidence is noisy, the classifier-as-teacher produces unreliable usefulness scores, and retriever optimization can amplify non-causal correlations. VERA instead follows a ``compress first, then train'' route: it first constructs path-validated evidence slices that retain the trigger, dependence path, and consequence while filtering irrelevant code. These refined units make classifier-conditioned usefulness scores cleaner. However, compression alone does not solve retrieval: the retriever must still be trained toward decision utility rather than lexical overlap, generic semantic similarity, or same-CWE matching.

\subsection{Design Implications}

The example yields two design implications. First, the knowledge base should not store historical vulnerabilities as raw functions or arbitrary chunks. It should expose compact evidence units whose anchors, dependencies, and consequences remain verifiable. Second, the retriever should not be optimized for generic code similarity alone. Since fine-grained query--evidence annotations are impractical, usefulness must be derived from the downstream decision process.

These implications motivate VERA's evidence construction and usefulness-aligned retriever learning.

\section{Approach}

VERA implements this idea: for vul\-ner\-a\-bil\-i\-ty-oriented RAG, retrieval should be optimized for \emph{decision utility} rather than generic code similarity. Given a query function $q$, VERA retrieves evidence slices from a historical evidence knowledge base $\mathcal{K}$ and uses the retrieved context to support a binary vulnerability decision $y \in \{0,1\}$. Historical patches and CVE descriptions are used only when constructing $\mathcal{K}$; they are not exposed as retrievable evidence for the final query. The design follows three invariants corresponding to the challenges in Section~I: (i) retrieval units should preserve trigger-bearing dependence paths, (ii) retriever supervision should reflect downstream decision usefulness, and (iii) retriever learning and classifier adaptation should not reinforce each other on the same samples.

\begin{figure*}[t]
    \centering
    \includegraphics[width=\textwidth]{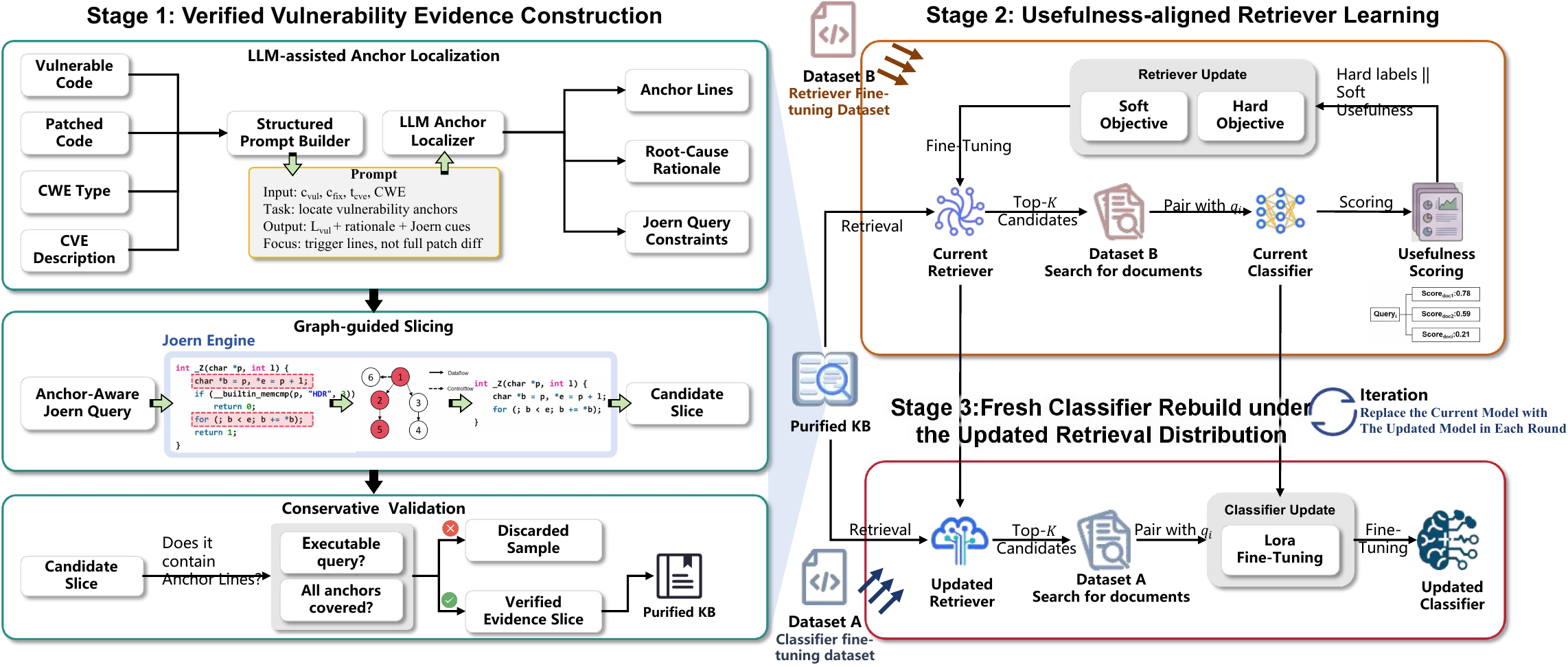}
    \caption{Overview of VERA. $D_K$, $D_B$, and $D_A$ are used for KB construction,
retriever optimization, and classifier adaptation, respectively. The frozen
classifier scores evidence on $D_B$; the updated retriever rebuilds contexts for
a fresh classifier on $D_A$.}
    \label{fig:vera-overview}
\end{figure*}

Figure~\ref{fig:vera-overview} presents the overall framework. To reduce co-adaptation between the retriever and the classifier, VERA assigns disjoint roles to three datasets: a retained evidence-slice set $D_K$, a classifier-adaptation split $D_A$, and a retriever-optimization split $D_B$. $D_K$ contains the retained slices used to build the evidence knowledge base $\mathcal{K}$; $D_A$ is used only for classifier training and validation; and $D_B$ is used only to optimize the retriever while the classifier remains frozen.
 This separation serves two purposes: it breaks the direct feedback loop between retriever and classifier on the same samples, and it makes retriever supervision closer to out-of-split decision utility.
Training proceeds in three stages. \textbf{Stage 1} builds a path-validated vulnerability-evidence knowledge base from historical vulnerability artifacts. \textbf{Stage 2} updates the retriever by distilling usefulness scores from the current classifier on $D_B$. \textbf{Stage 3} reconstructs a fresh classifier from the base LLM under the updated retrieval distribution on $D_A$. Stage 1 is executed once, whereas Stages 2 and 3 form an outer alternating loop:

\begin{equation}
(M^{(t)}, R^{(t)}) \xrightarrow{\text{Stage 2}} R^{(t+1)} \xrightarrow{\text{Stage 3}} M^{(t+1)}.
\end{equation}
Here, $R^{(0)}$ denotes the initial dense retriever, and $M^{(0)}$ denotes the initial classifier trained with contexts retrieved by $R^{(0)}$. The deployed system is the final pair $(R^{(T)}, M^{(T)})$.

\paragraph{Stage 1: Verified vulnerability evidence construction}
Stage 1 transforms historical vulnerable functions into compact evidence slices preserving the trigger-bearing dependence path. It processes 1,160 historical vulnerable source functions,
generating one Joern query per function; 328 queries pass admission
and yield 2,068 multi-path slices. For each candidate historical source function, we construct

\begin{equation}
x = (c_{vul}, c_{fix}, t_{cve}, \ell_{cwe}),
\end{equation}
where $c_{vul}$ is the vulnerable function, $c_{fix}$ is its corresponding patch, $t_{cve}$ is the CVE description, and $\ell_{cwe}$ is the CWE label. The patch serves only as a localization cue rather than as retrievable evidence. The output of this stage is therefore not a raw vulnerable function or a patch snippet, but a validated evidence slice admitted into $\mathcal{K}$ only after the following graph-based checks.

Stage 1 of Figure~\ref{fig:vera-overview} summarizes this construction pipeline. The complete anchor-localization prompt template is provided in the accompanying artifact.

\textit{LLM-assisted anchor localization.}
We prompt an LLM with $c_{vul}$, $c_{fix}$, $t_{cve}$, and $\ell_{cwe}$ to predict: (1) a set of vulnerability anchor lines $L_{vul}$ in the vulnerable function, (2) a brief root-cause explanation, and (3) executable Joern query constraints. This step is used to propose the statements most likely to participate in the vulnerability trigger. The LLM output is treated as a localization proposal rather than a trusted slice: whether the proposal becomes retrievable evidence is decided by the subsequent graph-guided slicing and validation steps.

\textit{Graph-guided slicing.}
Using the generated constraints, we construct a Joern-backed program graph~\cite{yamaguchi2014modeling} and perform static slicing over the relevant dependence paths. The returned nodes are mapped back to source lines to obtain a candidate slice $S_{slice}$. Unlike fixed-length chunking, this step aims to preserve the \emph{anchor--dependency--consequence} chain while filtering out vulnerability-irrelevant logic such as initialization, logging, and unrelated branches.

\textit{Conservative validation.}
Static slicing can still drift semantically in the presence of aliases, indirect calls, or complex pointer propagation. We therefore adopt a conservative admission rule. A candidate slice is retained only if the generated Joern query executes successfully, returns a non-empty result, and covers all located vulnerability anchors:

\begin{equation}
L_{vul} \subseteq S_{slice}.
\end{equation}

This criterion does not guarantee full semantic completeness; it only ensures that an accepted slice does not omit any previously located core anchor. The final knowledge base is
\begin{equation}
\mathcal{K} = \{d_1, d_2, \dots, d_{|\mathcal{K}|}\},
\end{equation}
where each $d_m$ is a path-validated vulnerability evidence slice. Stage-1 filtering applies only to historical functions used for offline KB construction, not to test queries. All test functions are evaluated using the constructed KB.

\paragraph{Stage 2: Usefulness-aligned retriever learning}
Stage 2 optimizes the retriever while freezing the current classifier $M^{(t)}$. The goal is to make the retriever prefer evidence that helps the classifier make the correct vulnerability decision, rather than evidence that is merely lexically or semantically close to the query. For each query-label pair $(q_i, y_i) \in D_B$, where $q_i$ denotes the function under analysis and $y_i \in \{0,1\}$ is its vulnerability label, we first retrieve the top-$k$ candidate evidence slices from $\mathcal{K}$ ($k=20$):
\begin{equation}
\mathcal{D}_i^{(t)} = \{d_{i,1}, d_{i,2}, \dots, d_{i,k}\} = R_k^{(t)}(q_i; \mathcal{K}).
\end{equation}
Each candidate slice is then paired with the query and scored independently by the frozen classifier:
\begin{equation}
p_{i,j}^{(t)} = p_{\phi^{(t)}}(y=1 \mid q_i, d_{i,j}),
\end{equation}
where $\phi^{(t)}$ denotes the parameters of $M^{(t)}$. We define the usefulness of $d_{i,j}$ as the classifier's probability assigned to the ground-truth label:
\begin{equation}
s_{i,j}^{(t)} = p_{\phi^{(t)}}(y_i \mid q_i, d_{i,j})
= y_i \cdot p_{i,j}^{(t)} + (1-y_i)\cdot(1-p_{i,j}^{(t)}).
\end{equation}
A higher score indicates that the evidence helps the frozen classifier correctly classify the query. For a vulnerable query, this means that the evidence supports the vulnerable label. For a safe query, because $\mathcal{K}$ contains vulnerability evidence only, useful evidence is evidence that does \emph{not} spuriously induce a false alarm. Thus, usefulness is defined by decision contribution rather than by category or surface similarity.

We normalize these usefulness scores into a teacher distribution:
\begin{equation}
P_{i,j}^{*} = \frac{s_{i,j}^{(t)}}{\sum_{m=1}^{k} s_{i,m}^{(t)}}.
\end{equation}
The retriever distribution is defined as
\begin{equation}
P_{\theta}(d_{i,j} \mid q_i) =
\frac{\exp(\operatorname{sim}_{\theta}(q_i, d_{i,j})/\tau)}
{\sum_{m=1}^{k}\exp(\operatorname{sim}_{\theta}(q_i, d_{i,m})/\tau)},
\end{equation}
where $\theta$ denotes the retriever parameters and $\tau$ is the temperature. We then optimize the retriever by minimizing
\begin{equation}
\mathcal{L}_{soft}
=
\sum_i \sum_{j=1}^{k}
P_{i,j}^{*}
\log
\frac{P_{i,j}^{*}}{P_{\theta}(d_{i,j} \mid q_i)}.
\end{equation}
This objective matches the retriever distribution to the classifier-conditioned teacher distribution while keeping the classifier fixed. Unlike binary relevance training, it preserves graded differences among candidate slices, from highly useful evidence to weak or misleading evidence. As a result, the retriever is optimized for \emph{decision utility} rather than generic lexical or semantic similarity.

\paragraph{Stage 3: Fresh classifier reconstruction under the updated retrieval distribution}
Once the retriever changes from $R^{(t)}$ to $R^{(t+1)}$, the classifier is exposed to a new context distribution. Continuing to fine-tune $M^{(t)}$ would entangle the benefit of improved retrieval with the classifier's previous adaptation history and may amplify teacher-specific errors. VERA instead reconstructs a fresh classifier from the base LLM under the updated retrieval distribution. Stage-3 optimization uses only $D_A^{\mathrm{tr}}$,
the 2,142-function training subset of $D_A$.

\textit{Rebuild contexts.}
We freeze $R^{(t+1)}$ and retrieve the top-$k$ evidence slices from $\mathcal{K}$ for each $(q_i, y_i) \in D_A^{\mathrm{tr}}$, with $k=1$ in Stage 3 and inference:
\begin{equation}
\mathcal{C}^{(t+1)}(q_i)
=
\{d_i^{(1)}, \dots, d_i^{(k)}\}
=
R_k^{(t+1)}(q_i; \mathcal{K}).
\end{equation}
This yields a new classifier-training set:
\begin{equation}
D_A^{(t+1)}
=
\{(q_i, \mathcal{C}^{(t+1)}(q_i), y_i)
\mid (q_i, y_i)\in D_A^{\mathrm{tr}}\}.
\end{equation}

\textit{Reset the classifier.}
We reload the original base LLM checkpoint rather than continuing from $M^{(t)}$. This reset keeps classifier training tied to the current retrieval distribution instead of to accumulated updates from earlier retrieval distributions.

\textit{Train a fresh classifier.}
With the retriever frozen, we optimize only the new classifier parameters $\phi^{(t+1)}$:
\begin{equation}
\mathcal{L}_{cls}(\phi)
=
-
\sum_{(q_i, y_i)\in D_A^{\mathrm{tr}}}
\log p_{\phi}(y_i \mid q_i, \mathcal{C}^{(t+1)}(q_i)).
\end{equation}
The resulting classifier $M^{(t+1)}$ is used both as the deployment classifier paired with $R^{(t+1)}$ and as the teacher in the next round of Stage 2. Alternation stops when validation performance no longer improves.
\section{Experimental Design}
\subsection{Research Questions}

We study the following four research questions:

\begin{itemize}
    \item \textbf{RQ1: Overall effectiveness.} Does VERA outperform representative zero-shot RAG and fine-tuned baselines on the primary held-out benchmark, and does its advantage transfer to an external dataset?

    \item \textbf{RQ2: Effect of Stage-1 evidence construction.} How much do graph-guided slicing and conservative path validation contribute
     to downstream vulnerability detection?

    \item \textbf{RQ3: Effect of usefulness-aligned retriever learning.} Does classifier-conditioned soft supervision outperform generic retrieval and hard-label retriever optimization?

    \item \textbf{RQ4: Effect of the decoupled alternating protocol.} Are data disjointness, fresh classifier reconstruction, and alternating optimization necessary for the final performance and training stability?
\end{itemize}

% RQ2--RQ4 are answered through targeted ablations that isolate the contribution of each stage in VERA.

\subsection{Datasets and Metrics}

We evaluate VERA on three datasets. Following
 VERA's decoupled training design, we separate data roles: $D_K$ and $D_B$ are derived from PrimeVul, and $D_A$ from DiverseVul. All reported results are measured on held-out test sets.

We focus on six CWEs (119, 125, 190, 415, 416, and 787) because their clearer data/control dependencies better suit our current LLM-guided slicing pipeline and sufficient historical samples are available. Other CWEs average only 32 vulnerable--patched pairs, with approximately 12.5\% successfully parsed. The same CWE filter
is applied to all test sets.

\textbf{PrimeVul~\cite{ding2024vulnerability}.}
We preserve PrimeVul's official deduplicated chronological split and apply six-CWE filtering within each official partition. The official training split ultimately yields two disjoint subsets: retained source functions for constructing the vulnerability-evidence knowledge base $\mathcal{K}$, and the retriever-optimization split $D_B$. From the official test split, we randomly sample 876 examples to form the primary held-out benchmark.

\textbf{DiverseVul~\cite{chen2023diversevul}.}
After applying the same CWE filtering, we split the retained data at a ratio of approximately 9:1. We use 2,380 examples as $D_A$ for classifier
training and validation in Stage 3. The remaining 303 examples form an additional held-out test set. Compared with PrimeVul, DiverseVul is more heterogeneous and therefore provides a harder setting for evaluating classifier adaptation.

\textbf{SVEN~\cite{he2023large}.}
SVEN is used as an external test set. After applying the same CWE filtering, we randomly sample 542 examples. SVEN is never used for knowledge-base construction, retriever optimization, or classifier fine-tuning, and is included solely to assess cross-dataset transfer rather than project-disjoint generalization.

In random sampling, we use a fixed seed of 42 and preserve the vulnerable/benign ratio after six-CWE filtering. We will release the sampled instance identifiers with the artifact.

To provide a clear overview of our data partitioning, Table~\ref{tab:data-split} details the exact number of vulnerable and benign samples allocated to each stage of the VERA pipeline. The $D_K$, $D_B$, and $D_A$ partitions are disjoint at the source-function instance level, but this alone does not rule out project or near-duplicate overlaps with evaluation data. We examine these overlaps in RQ1.
\begin{table}[htbp]
  \centering
  \caption{Data splits and roles in VERA. $D_K$ counts evidence slices, whereas the other splits count function instances.}
  \label{tab:data-split}
  \renewcommand{\arraystretch}{1.15}
  \resizebox{\columnwidth}{!}{
  \begin{tabular}{l ccc l}
    \toprule
    \textbf{Split} & \textbf{Vulnerable} & \textbf{Benign} & \textbf{Total} & \textbf{Role in Pipeline} \\
    \midrule
    \multicolumn{5}{l}{\textit{Training \& Adaptation Phases}} \\
    $D_K$  (slices) & 2,068 & 0 & 2,068 & KB construction (vulnerable evidence only) \\
    $D_B$ & 4,016 & 4,756 & 8,772 & Retriever optimization \\
    $D_A$ & 1,210 & 1,170 & 2,380 & Classifier adaptation \\
    \midrule
    \multicolumn{5}{l}{\textit{Evaluation Phases}} \\
    PrimeVul (Test) & 487 & 389 & 876 & Primary held-out evaluation \\
    DiverseVul (Test) & 147 & 156 & 303 & Secondary held-out evaluation \\
    SVEN            & 273 & 269 & 542 & External evaluation \\
    \bottomrule
  \end{tabular}
  }
\end{table}

\begin{table*}[t]
  \centering
  \caption{Main results on PrimeVul and external SVEN. Bold and underline mark the best and second-best results.}
  \label{tab:main-results}
  \renewcommand{\arraystretch}{1.15}
  \begin{tabular}{l c ccc ccc}
    \toprule
    \multirow{2}{*}{\textbf{Method}} & \multirow{2}{*}{\textbf{Fine-tuning}} & \multicolumn{3}{c}{\textbf{PrimeVul}} & \multicolumn{3}{c}{\textbf{SVEN}} \\
    \cmidrule(lr){3-5} \cmidrule(lr){6-8}
    & & \textbf{Prec.} & \textbf{Rec.} & \textbf{F1} & \textbf{Prec.} & \textbf{Rec.} & \textbf{F1} \\
    \midrule
    \multicolumn{8}{l}{\textit{Prompting \& Multi-Agent Methods}} \\
    DeepSeek-V3.2 (CoT) & $\times$     & 0.7067 & 0.2177 & 0.3328 & 0.4854 & 0.4249 & 0.4531 \\
    VulTrial             & $\times$     & 0.5288 & 0.1129 & 0.1861 & \textbf{0.6092} & 0.1941 & 0.2944 \\
    \midrule
    \multicolumn{8}{l}{\textit{Retrieval-Augmented Methods (Zero-shot)}} \\
    Vul-RAG             & $\times$     & 0.4163 & 0.4292 & 0.4226 & 0.4621 & 0.4908 & 0.4760 \\
    \textbf{VERA-Retriever}      & $\times$     & 0.6738 & 0.6448 & 0.6590 & 0.5319 & 0.6410 & 0.5814 \\
    \midrule
    \multicolumn{8}{l}{\textit{Fine-tuned Vulnerability Detection Methods}} \\
    LineVul             & $\checkmark$ & 0.7375 & 0.5770 & 0.6475 & 0.4727 & 0.5714 & 0.5174 \\
    ReGVD               & $\checkmark$ & \underline{0.7887} & 0.6283 & 0.6994 & 0.5231 & 0.6227 & 0.5686 \\
    VulLLM              & $\checkmark$ & 0.6970 & \underline{0.8172} & \underline{0.7524} & 0.5117 & \textbf{0.8828} & \underline{0.6478} \\
    ReVD                & $\checkmark$ & 0.5780 & 0.4107 & 0.4802 & 0.5495 & 0.4469 & 0.4929 \\
    \textbf{VERA}                & $\checkmark$ & \textbf{0.7890} & \textbf{0.8214} & \textbf{0.8048} & \underline{0.5873} & \underline{0.8498} & \textbf{0.6946} \\
    \bottomrule
  \end{tabular}
\end{table*}
We report \textbf{Precision}, \textbf{Recall}, and \textbf{F1}. F1 is the primary metric, while Precision is particularly important because false positives directly increase manual triage cost in practical vulnerability auditing. All metrics are computed from $TP$, $FP$, and $FN$ in the standard way. For pair-wise evaluation, we additionally report \textbf{Pair-wise Correct (P-C)}, which counts a vulnerable--patched pair as correct only when both versions are classified correctly. We further report P-V, P-B, and P-R, denoting pairs in which both versions are predicted as vulnerable, both are predicted as benign, or the vulnerable and patched predictions are reversed, respectively. For retrieval-level analysis, we report two descriptive metrics. \textbf{CWE Hit@1} measures whether the top-1 retrieved evidence slice has the same CWE label as the query. This metric captures mechanism-level label matching, but it does not necessarily imply usefulness for the final decision. We therefore also report \textbf{U-Hit@1}, a task-specific top-1 utility hit rate based on the same classifier-conditioned criterion used in Stage 2. Let $d_i^{(1)} = R_1(q_i;\mathcal{K})$ denote the top-1 evidence returned by retriever $R$ for query $q_i$, and let $s_i(d_i^{(1)}) = p_{\phi^\star}(y_i \mid q_i,d_i^{(1)})$, where $\phi^\star$ is a fixed evaluation teacher shared by all retrievers. We use the Round-0 classifier $M^{(0)}$ as the fixed
evaluation teacher for U-Hit@1 across all retrievers. We define:
\begin{equation}
\mathrm{U\text{-}Hit@1}(R) = \frac{1}{N}\sum_{i=1}^{N}\mathbf{1}\left[s_i(d_i^{(1)}) > 0.5\right].
\end{equation}
U-Hit@1 is a diagnostic retrieval metric rather than a human-labeled relevance metric. It follows the common retriever-distillation practice of using a fixed downstream model or teacher as a proxy assessor of retrieval usefulness, but adapts the proxy from answer likelihood to vulnerability-label correctness. We use a fixed evaluation teacher shared by all retrievers to avoid giving VERA a metric-specific advantage. Therefore, U-Hit@1 should be interpreted as an operational proxy for decision utility, not as a standard  benchmark.
%\hy{how is U-HIT defined? also, maybe cite some papers that also use these metrics.\jd{Thank you. I have added the description of the definition. However, for this non-end-to-end evaluation, we are not aware of any existing metrics in the vulnerability detection literature. The metric used here is self-defined and is intended to evaluate the retriever's performance in isolation.}}

\subsection{Baselines}

We compare VERA against state-of-the-art baselines categorized into three evaluation paradigms.

\textbf{Prompting \& Multi-Agent Methods.}
To establish a foundation without external knowledge or fine-tuning, we evaluate the base LLM, DeepSeek-V3.2~\cite{liu2025deepseek}, using the Chain-of-Thought (CoT) prompting strategy introduced in PrimeVul~\cite{ding2024vulnerability}. We also include \textbf{VulTrial}~\cite{widyasari2025let}, a representative multi-agent framework relying on the model's internal reasoning.

\textbf{Retrieval-Augmented Methods (Zero-shot).}
We use \textbf{Vul-RAG}~\cite{du2024vul} as the representative knowledge-augmented baseline. To isolate retrieval quality, all zero-shot comparisons use DeepSeek-V3.2 as the identical discriminator, varying only the retrieval mechanism. Here, \textbf{VERA-Retriever} denotes our Stage-1 knowledge base combined with the final usefulness-aligned retriever, without classifier fine-tuning.

\textbf{Fine-tuned Vulnerability Detection Methods.}
We compare VERA against supervised detectors including \textbf{LineVul}~\cite{fu2022linevul}, \textbf{ReGVD}~\cite{nguyen2022regvd}, \textbf{VulLLM}~\cite{du2024generalization}, and \textbf{ReVD}~\cite{wen2025boosting}. In this setting, \textbf{VERA} denotes the full pipeline where the classifier is retrained on contexts from our final retriever.

Supervised baselines share $D_A$'s 2,142 training and 238 validation functions with VERA, selecting checkpoints by validation F1. The function-level test sets are matched across methods. Auxiliary supervision follows each method: ReVD uses diff-derived reasoning, Triplet-SFT, and preference optimization; VERA uses $D_K$ and $D_B$. Official hyperparameters are used without additional search or test-set tuning.

\textbf{Ablation Variants.}
For stage-specific ablation, we include four internal reference variants:
\begin{itemize}
    \item \textbf{W/o Retriever}: Direct LLM adaptation.
    \item \textbf{W/Orig. Retriever}: Uses the Stage-1 knowledge base but retrieves via the initial generic dense retriever.
    \item \textbf{W/Hard Retriever}: Uses the Stage-1 knowledge base, but the retriever is optimized with hard labels instead of soft usefulness supervision.
    \item \textbf{W/Marginal Retriever}: Uses the Stage-1 knowledge base, but optimizes the retriever using the marginal contribution of the evidence ($\Delta_{i,j} = p(y_i \mid q_i, d_{i,j}) - p(y_i \mid q_i)$) to strictly isolate utility from the query's base difficulty.
\end{itemize}
These variants allow us to decompose VERA's gains into the effects of evidence construction and usefulness-aligned retriever learning.

Finally, Snopy~\cite{cao2024snopy} and LLMxCPG~\cite{lekssays2025llmxcpg} are closely related but rely on different task interfaces or representations. To avoid confounded comparisons, we discuss them qualitatively in the Related Work section rather than evaluating them numerically.

\subsection{Implementation Details}

We evaluate three downstream classifier backbones with different architectures and scales: DeepSeek-Coder-6.7B~\cite{guo2024deepseek}, Qwen2.5-Coder-7B-Instruct, and Qwen2.5-3B-Instruct~\cite{hui2024qwen2}. DeepSeek-V3.2~\cite{liu2025deepseek} is used for Stage-1
construction ($T=0.1$) and as the fixed discriminator in zero-shot
RAG comparisons. All classifier adaptations use LoRA~\cite{hu2022lora} with rank $r=32$, learning rate $4 \times 10^{-4}$, and 2 training epochs.

For the retriever, we initialize the dual encoder from Qwen3-Embedding-0.6B~\cite{zhang2025qwen3}. In Stage 2, the retriever is optimized for 6 epochs with learning rate $5 \times 10^{-6}$, and the temperature in the soft-supervision objective is set to $\tau = 0.2$.

We reserve 238 of the 2,380 $D_A$ instances
(10\%) as a fixed validation set, leaving 2,142
for classifier training. Round 0 trains the initial
classifier using Original Dense. In each subsequent
round, the retriever is trained for six epochs on
$D_B$ with the classifier frozen, followed by a
fresh classifier trained for two epochs on the training subset of $D_A$
with the retriever frozen. At most three rounds are evaluated. Round 1 is selected by validation F1; the trajectories in
Table~\ref{tab:coev-rounds} and Figure~\ref{fig:score-distribution}
are used only for post-hoc analysis, not model selection.

To control computational cost, we run the full Stage 2--Stage 3
alternating loop only with Qwen2.5-Coder-7B-Instruct as the teacher classifier. The learned retriever is then frozen and reused to rebuild contexts for DeepSeek-Coder-6.7B and Qwen2.5-3B-Instruct. Reusing the retriever avoids repeating retriever optimization and teacher scoring per backbone.
% \hy{any cost analysis in evaluation? like computational time/cost, etc} \jd{Thanks. We will add a computational-cost subsection. We will report one-time costs for evidence construction and retriever/classifier training, as well as recurring inference costs. We will also separate amortized costs from per-query latency, because Stage 1 and retriever training are offline while deployment only requires retrieval plus classifier inference.}

\begin{table}[t]
\centering
\caption{Computational cost and inference latency.}
\label{tab:cost}
\begingroup
\begin{tabular}{lcc}
\toprule
\textbf{Method} & \textbf{Training GPU-h} & \textbf{Latency (ms/query)} \\
\midrule
LineVul & 3.1  & 280 \\
ReGVD   & 0.32 & 230 \\
VulLLM  & 6.8  & 320 \\
ReVD    & 11.3 & 11,500 \\
VERA    & 10.9 & 540 \\
\bottomrule
\end{tabular}
\endgroup
\end{table}

On RTX 5880 GPUs (Table~\ref{tab:cost}), VERA training includes teacher scoring and round selection, excluding offline Stage-1 and repeated runs. VERA latency includes retrieval/classification; ReVD includes generation. Offline Stage 1 processes 1,160 historical source functions in \mbox{129,928 s (36.1 h)} of wall-clock time, covering the entire Stage-1 pipeline.

\section{Experimental Results and Analysis}

\noindent\textbf{RQ1: Overall effectiveness.}
Table~\ref{tab:main-results} supports two complementary conclusions. In zero-shot RAG, where DeepSeek-V3.2 is fixed and only retrieval changes, VERA-Retriever improves F1 from 0.4226 to 0.6590 on PrimeVul and from 0.4760 to 0.5814 on SVEN compared to Vul-RAG. On PrimeVul, precision rises from 0.4163 to 0.6738, while recall also increases from 0.4292 to 0.6448. This pattern is exactly what we would expect if cleaner evidence and better retrieval alignment reduce false alarms caused by mechanism-misaligned matches.

\begin{table}[t]
\centering
\caption{Pair-wise evaluation on PrimeVul (\%). We report all four pair outcomes: P-C, P-V, P-B, and P-R.}
\label{tab:pc-evaluation}
\begingroup
\resizebox{\columnwidth}{!}{
\begin{tabular}{llcccc}
\toprule
\textbf{Setting} & \textbf{Method}
& \textbf{P-C $\uparrow$}
& \textbf{P-V $\downarrow$}
& \textbf{P-B $\downarrow$}
& \textbf{P-R $\downarrow$} \\
\midrule
\multirow{4}{*}{Zero-shot}
& DeepSeek-V3.2 (CoT) & 9.01  & 9.93  & 74.36 & 6.70 \\
& VulTrial        & 11.03 & 3.91  & 77.24 & 7.82 \\
& Vul-RAG         & 6.93 & 27.71 & 60.05 & 5.31 \\
& VERA-Retriever & 24.48 & 39.95 & 28.18 & 7.39 \\
\midrule
\multirow{5}{*}{Fine-tuned}
& LineVul         & 1.39  & 81.52 & 15.47 & 1.62 \\
& ReGVD           & 1.85  & 58.43 & 37.41 & 2.31 \\
& VulLLM          & 9.70  & 75.06 & 8.08  & 7.16 \\
& ReVD            & 16.09 & 57.01 & 24.60 & 2.30 \\
& VERA            & 16.17 & 56.12 & 21.25 & 6.47 \\
\bottomrule
\end{tabular}}
\endgroup
\par\vspace{2pt}
{\footnotesize\raggedright
\textit{Note.} ReVD/VulTrial: 435 pairs; others: 433
(two excluded for inconsistent commit metadata).
Comparisons are supplementary and descriptive, not strictly matched.\par}
\end{table}
\begin{table*}[t]
  \centering
  \caption{Effect of retriever learning strategies across classifier backbones. All retrieval variants share the same verified evidence knowledge base. $\Delta$F1 denotes the absolute F1-point change relative to \textit{W/o Retriever}. Best results are in bold.}
  \label{tab:retriever-learning}

  \begingroup
  \small
  \setlength{\tabcolsep}{3.5pt}
  \renewcommand{\arraystretch}{1.05}

  % Reserve separate, fixed-width areas for F1 and significance marks.
  \newcommand{\VERAFOne}[2]{%
    \makebox[3.2em][r]{#1}%
    \makebox[2.6em][l]{\ensuremath{^{#2}}}%
  }

  \begin{tabular*}{\textwidth}
    {@{\extracolsep{\fill}}llrrrrrrrr@{}}
    \toprule
    \multirow{2}{*}{%
      \shortstack[l]{\textbf{Classifier}\\\textbf{Backbone}}}
      & \multirow{2}{*}{\textbf{Retriever Setup}}
      & \multicolumn{4}{c}{\textbf{PrimeVul}}
      & \multicolumn{4}{c}{\textbf{DiverseVul}} \\
    \cmidrule(lr){3-6}
    \cmidrule(lr){7-10}
      & & \textbf{Prec.} & \textbf{Rec.}
      & \VERAFOne{\textbf{F1}}{}
      & \textbf{$\Delta$F1 (pp)}
      & \textbf{Prec.} & \textbf{Rec.}
      & \VERAFOne{\textbf{F1}}{}
      & \textbf{$\Delta$F1 (pp)} \\
    \midrule

    \multirow{5}{*}{\textit{Qwen-7B}}
      & W/o Retriever
      & 0.7208 & 0.7844 & \VERAFOne{0.7512}{} & --
      & 0.6065 & 0.6395 & \VERAFOne{0.6225}{} & -- \\
      & W/Orig. Retriever
      & 0.7746 & 0.7762 & \VERAFOne{0.7754}{} & +2.42
      & 0.6258 & 0.6939 & \VERAFOne{0.6581}{} & +3.56 \\
      & W/Hard Retriever
      & 0.7872 & 0.7823 & \VERAFOne{0.7848}{} & +3.36
      & 0.6709 & 0.7211 & \VERAFOne{0.6951}{} & +7.26 \\
      & W/Marginal Retriever
      & \textbf{0.8053} & 0.8070
      & \VERAFOne{\textbf{0.8062}}{} & \textbf{+5.50}
      & 0.6645 & 0.6871 & \VERAFOne{0.6756}{} & +5.31 \\
      & W/Soft Retriever
      & 0.7890 & \textbf{0.8214}
      & \VERAFOne{0.8048}{\ast\ast\ast\dagger\dagger} & +5.36
      & \textbf{0.6792} & \textbf{0.7347}
      & \VERAFOne{\textbf{0.7059}}{\ast\ast\ast\dagger}
      & \textbf{+8.34} \\
    \midrule

    \multirow{5}{*}{\textit{Qwen-3B}}
      & W/o Retriever
      & 0.6907 & \textbf{0.8850} & \VERAFOne{0.7759}{} & --
      & 0.6011 & \textbf{0.7279} & \VERAFOne{0.6585}{} & -- \\
      & W/Orig. Retriever
      & 0.7853 & 0.8111 & \VERAFOne{0.7980}{} & +2.21
      & 0.6582 & 0.7075
      & \VERAFOne{\textbf{0.6820}}{} & \textbf{+2.35} \\
      & W/Hard Retriever
      & 0.7762 & 0.8049 & \VERAFOne{0.7903}{} & +1.44
      & 0.6442 & 0.7143 & \VERAFOne{0.6774}{} & +1.89 \\
      & W/Marginal Retriever
      & \textbf{0.7942} & 0.7926 & \VERAFOne{0.7934}{} & +1.75
      & \textbf{0.6689} & 0.6735 & \VERAFOne{0.6712}{} & +1.27 \\
      & W/Soft Retriever
      & 0.7910 & 0.8316
      & \VERAFOne{\textbf{0.8108}}{\ast\ast\dagger}
      & \textbf{+3.49}
      & 0.6667 & 0.6803 & \VERAFOne{0.6734}{\ast} & +1.49 \\
    \midrule

    \multirow{5}{*}{\textit{DeepSeek-6.7B}}
      & W/o Retriever
      & 0.7891 & 0.6838 & \VERAFOne{0.7327}{} & --
      & 0.6266 & 0.6735 & \VERAFOne{0.6492}{} & -- \\
      & W/Orig. Retriever
      & 0.7587 & 0.6263 & \VERAFOne{0.6862}{} & -4.65
      & 0.5778 & 0.5306 & \VERAFOne{0.5532}{} & -9.60 \\
      & W/Hard Retriever
      & 0.7444 & \textbf{0.8131} & \VERAFOne{0.7772}{} & +4.45
      & 0.6092 & \textbf{0.7211} & \VERAFOne{0.6604}{} & +1.12 \\
      & W/Marginal Retriever
      & \textbf{0.8009} & 0.7680 & \VERAFOne{0.7841}{} & +5.14
      & \textbf{0.6828} & 0.6735
      & \VERAFOne{\textbf{0.6781}}{} & \textbf{+2.89} \\
      & W/Soft Retriever
      & 0.7645 & \textbf{0.8131}
      & \VERAFOne{\textbf{0.7881}}{\ast\ast\ast\dagger\dagger\dagger}
      & \textbf{+5.54}
      & 0.6352 & 0.6871
      & \VERAFOne{0.6601}{\ast\dagger\dagger\dagger} & +1.09 \\
    \bottomrule
  \end{tabular*}

  \par\vspace{2pt}
  {\raggedright
  With a fixed KB, five independent Stage-2/Stage-3 runs
  (Qwen-7B, PrimeVul) yield F1 scores (\%, mean $\pm$ SD) of
  $79.5\pm0.6$ (Soft), $78.8\pm0.8$ (Hard), and
  $79.2\pm0.7$ (Marginal).\par}

  {\raggedright\footnotesize
  \emph{Note.} Significance is tested on F1 by one-sided paired
  bootstrap resampling:
  $^{\ast}$/$^{\ast\ast}$/$^{\ast\ast\ast}$ denote
  $p<0.05/0.01/0.001$ vs. W/o Retriever;
  $^{\dagger}$/$^{\dagger\dagger}$/$^{\dagger\dagger\dagger}$ denote
  $p<0.05/0.01/0.001$ vs. W/Orig. Retriever.\par}
  \endgroup
\end{table*}

In the fine-tuned setting, the full VERA pipeline further converts this retrieval advantage into end-to-end detection gains. Compared with ReGVD, VERA improves F1 by 10.54 points on PrimeVul and 12.60 points on SVEN. Notably, the PrimeVul gain does not come from a conservative precision--recall trade-off: precision is essentially unchanged (0.7890 vs.\ 0.7887), whereas recall increases substantially from 0.6283 to 0.8214. On SVEN, VERA improves both precision and recall. Together, these results indicate that better evidence first reduces mechanism-misaligned retrieval noise, and then enables the downstream classifier to recover substantially more true positives under the improved context distribution.

\noindent\textbf{Cleaned Evaluation.}
To assess potential data overlap and its impact on the results, we check project and code-level overlaps across KB sources, training, validation, and test sets. Incomplete metadata prevented comprehensive
commit- and CVE-level overlap checks.
Code similarity is screened sequentially using RapidFuzz
(top-500, threshold 80), Dolos (threshold 0.70), and Jaccard
similarity ($>0.90$).
The PrimeVul, DiverseVul, and SVEN test sets share 11, 4, and 7 projects with training-related data, respectively.
Project overlap alone does not lead to removal; we exclude test functions with a reference match passing all three thresholds.
This excludes 24, 8, and 14 functions, leaving 852, 295, and 528 test instances, respectively.
Cleaning affects only test sets; the KB and all model checkpoints remain unchanged, with no retraining.
On the same retained test instances, VERA achieves F1 scores of 79.5\% and 68.2\% on PrimeVul and SVEN, outperforming VulLLM (74.8\% and 64.0\%) by 4.7 and 4.2 percentage points, respectively.
The performance advantage thus remains after cleaning.
These results are reported separately from the original evaluation.
As projects remain shared across partitions, the results support function-level cross-dataset transfer, not project-disjoint generalization.

\noindent\textbf{Deep Dive: Pair-wise Evaluation for Mechanism Understanding.}
End-to-end metrics may miss whether a model distinguishes vulnerable code from its exact patch. Table~\ref{tab:pc-evaluation} reports P-C, P-V, P-B, and P-R on the original paired PrimeVul test set. In the fine-tuned setting, VERA is essentially tied with ReVD in P-C (16.17\% vs.\ 16.09\%) despite its substantially higher function-level F1. Relative to ReVD, VERA reduces P-B from 24.60\% to 21.25\% and P-V from 57.01\% to 56.12\%, but P-R increases from 2.30\% to 6.47\%. Thus, the reduction in pairs jointly predicted as benign does not translate into a meaningful increase in jointly correct vulnerable--patched decisions. This is consistent with the different objectives: F1 evaluates functions individually, whereas P-C requires both versions of a pair to be classified correctly. VERA has no explicit paired objective, so its function-level gains do not establish superior vulnerable--patched discrimination over ReVD. In the zero-shot setting, VERA-Retriever achieves higher P-C than VulTrial (24.48\% vs.\ 11.03\%); we treat these pair-wise results as supplementary rather than the primary comparison objective.

% --- 新增部分结束 ---

\begin{tcolorbox}[
  colback=gray!8,
  colframe=black,
  arc=3pt,
  boxrule=0.6pt,
  boxsep=0pt,
  left=5pt,
  right=5pt,
  top=3pt,
  bottom=3pt,
  before skip=3pt,
  after skip=3pt
]
\itshape
\noindent\textbf{Answer to RQ1.} VERA achieves the best F1 on PrimeVul and
external SVEN. VERA-Retriever isolates the retrieval gain over Vul-RAG; after classifier adaptation, VERA improves recall while maintaining competitive precision. Pair-wise evaluation shows higher zero-shot P-C for VERA-Retriever, while fine-tuned VERA remains essentially tied with ReVD in P-C; therefore, the function-level gains do not establish superior vulnerable--patched discrimination.
\end{tcolorbox}

\noindent\textbf{RQ2: Effect of Stage-1 evidence construction.}

Table~\ref{tab:kb-construction}(C) empirically tests the Route-A/Route-B contrast in Figure~\ref{fig:motivation}: retrieving from raw coarse-grained functions yields less useful context than constructing
path-preserving evidence slices. Replacing raw functions with unvalidated slices already improves F1 by 4.32 points on PrimeVul and 3.91 points on DiverseVul, confirming that finer-grained evidence units make retrieved context more useful. However, the additional gain from conservative validation is equally important. Compared with unvalidated slices, Verified Slices improve precision by 3.82 points on PrimeVul and 3.75 points on DiverseVul, while increasing F1 to 0.7980 and 0.6820, respectively. This shows that Stage 1 is not merely shortening code—although it compresses the average document length from 1091.03 to 267.77 tokens (a 75.5\% reduction in retrieved-context length and therefore in the
token budget passed to the downstream LLM)—it also rejects candidates with failed queries, empty results, or missing proposed anchors.

\begin{table}[t]
\centering
\caption{Evidence construction controls (\%).}
\label{tab:matched-length}
\label{tab:patched-evidence}
\label{tab:kb-construction}

\begingroup
\small
\setlength{\tabcolsep}{3pt}
\renewcommand{\arraystretch}{1.03}

\begin{minipage}{\columnwidth}
\setlength{\parindent}{0pt}

% A. Matched-length control
\textit{A. Matched-length control}\par
{\footnotesize Qwen-7B; PrimeVul; mean F1 (\%), five runs}\par
\vspace{2pt}

\begin{tabular*}{\linewidth}{
  @{\extracolsep{\fill}}
  p{0.51\linewidth}cc@{}
}
\toprule
\textbf{Evidence representation}
& \shortstack{\textbf{Original}\\\textbf{Dense}}
& \shortstack{\textbf{Soft}\\\textbf{alignment}} \\
\midrule
Patch-centered windows & 75.3 & 77.0 \\
Verified slices & 77.1 & \textbf{79.5} \\
\bottomrule
\end{tabular*}

\par\vspace{4pt}

% B. Patched-evidence ablation
\textit{B. Matched patched-evidence ablation}\par
{\footnotesize Qwen-7B; PrimeVul}\par
\vspace{2pt}

\begin{tabular*}{\linewidth}{
  @{\extracolsep{\fill}}
  lccc@{}
}
\toprule
\textbf{KB}
& \textbf{Prec.}
& \textbf{Rec.}
& \textbf{F1} \\
\midrule
Vulnerable-only
& 78.90
& \textbf{82.14}
& \textbf{80.48} \\
+ Patched evidence
& \textbf{79.80}
& 77.00
& 78.38 \\
\bottomrule
\end{tabular*}

\par\vspace{4pt}

% C. Unvalidated versus verified slices
\textit{C. Stage-1 evidence construction}\par
{\footnotesize Qwen-3B; original evaluation}\par
\vspace{2pt}

\setlength{\tabcolsep}{2pt}

\begin{tabular*}{\linewidth}{
  @{\extracolsep{\fill}}
  lcccccc@{}
}
\toprule
\multirow{2}{*}{\textbf{Evidence}}
& \multicolumn{3}{c}{\textbf{PrimeVul}}
& \multicolumn{3}{c}{\textbf{DiverseVul}} \\
\cmidrule(lr){2-4}
\cmidrule(lr){5-7}
& \textbf{Prec.}
& \textbf{Rec.}
& \textbf{F1}
& \textbf{Prec.}
& \textbf{Rec.}
& \textbf{F1} \\
\midrule
Raw Functions
& 69.68
& 75.98
& 72.69
& 57.87
& 70.07
& 63.38 \\
Unvalidated
& 74.71
& 79.47
& 77.01
& 62.07
& \textbf{73.47}
& 67.29 \\
Verified
& \textbf{78.53}
& \textbf{81.11}
& \textbf{79.80}
& \textbf{65.82}
& 70.75
& \textbf{68.20} \\
\bottomrule
\end{tabular*}

\end{minipage}
\endgroup
\end{table}

\noindent\textbf{Matched-length Control.}
Table~\ref{tab:matched-length}(A) compares verified slices with patch-centered windows at matched effective evidence lengths, holding historical sources, candidate units, classifier initialization, update budgets, and selection settings fixed. Windows center on historical patch anchors without test-query patches. Slicing adds 1.8--2.5 F1 points with fixed retrieval objectives; alignment adds 1.7--2.4 with fixed representations. Context shortening alone cannot explain the gains.

The recall of Verified Slices on DiverseVul is slightly lower than that of unvalidated slices (0.7075 vs.\ 0.7347), which is consistent with the intended trade-off. Stage 1 processes 1,160 historical vulnerable source functions and generates one Joern query per function. Of these queries, 328 (28.3\%) pass verification and generate 2,068 evidence slices.
The remaining 832 queries fail verification, so their source functions are excluded from KB indexing but remain among $D_B$'s 8,772 instances.
Of the 1,160 queries, 533 (45.9\%) fail to execute successfully, while 299 (25.8\%) execute successfully but return empty results or results that do not cover all located vulnerability anchors.
For CWE-119/125/190/415/416/787, the input/retained function counts are 350/95, 295/85, 105/31, 30/7, 165/49, and 215/61, corresponding to retention rates of 27.1/28.8/29.5/23.3/29.7/28.4\%.
Project-level retention rates range from 0 to 33.3\%.
Project counts and detailed per-project input, retained, and slice counts appear in the artifact. Stage 1 is therefore a conservative, precision-oriented filter: it deliberately sacrifices some coverage to retain evidence with stronger anchor integrity.

\noindent\textbf{Retained-Slice Audit.}
The three experts in RQ3 independently audit 100 randomly sampled retained slices against their source functions and patches; majority vote identifies 89 complete trigger--dependency--consequence paths. The remaining 11 miss prerequisites (7), dependencies (3), or contain an incorrect anchor (1). Stage-1 admission does not guarantee semantic completeness.

\noindent\textbf{Patched-Evidence Ablation.}
Adding matched patched evidence to the vulnerable-only KB under identical retrieval and classifier settings raises precision but lowers recall and F1 (Table~\ref{tab:patched-evidence}(B)), indicating a conservative prediction trade-off.

\begin{tcolorbox}[
  colback=gray!8,
  colframe=black,
  arc=3pt,
  boxrule=0.6pt,
  boxsep=0pt,
  left=5pt,
  right=5pt,
  top=3pt,
  bottom=3pt,
  before skip=3pt,
  after skip=3pt
]
\itshape
\noindent\textbf{Answer to RQ2.} Stage-1 construction improves F1 over matched-length windows; anchor validation improves precision, confirming the value of compact, anchor-preserving evidence. Matched-length controls show that the gains are not due to shorter context alone. The retained-slice audit confirms mostly complete vulnerability paths but no guarantee of semantic completeness, while patched evidence improves precision at the cost of recall and F1.
\end{tcolorbox}

% \begin{mybox}
% \textbf{Answer to RQ2.} Stage-1 construction improves F1 over raw functions; anchor validation improves precision, confirming the value of compact, anchor-preserving evidence.
% \end{mybox}

\noindent\textbf{RQ3: Effect of usefulness-aligned retriever learning.}
This experiment tests the second implication of Figure~\ref{fig:motivation}: after evidence
compression, the retriever still needs decision-oriented supervision rather than generic
similarity or hard relevance labels. All variants except \textit{W/o Retriever} use the same verified evidence knowledge base, so the only changing factor is the retriever-learning strategy.

Table~\ref{tab:retriever-learning} isolates retriever-learning objectives with a shared verified evidence base. For DeepSeek-6.7B, adding Original Dense reduces F1 from 73.27\% to 68.62\% on PrimeVul and from 64.92\% to 55.32\% on DiverseVul; usefulness alignment restores it to 78.81\% and 66.01\%, respectively. This shows that retrieval is not uniformly beneficial and suggests model sensitivity to poorly aligned context.

Hard-label training outperforms Original Dense in four of six settings but collapses graded usefulness into binary targets. Across six model--dataset settings, Soft has the highest mean F1 gain over no retrieval (4.22 points), versus 3.25 for Hard and 3.64 for Marginal. Soft does not dominate all settings: Marginal is slightly higher on Qwen-7B/PrimeVul, while Hard remains competitive in some smaller-backbone settings.

\noindent\textbf{Training Variation and Objective Sensitivity.}
With the KB fixed, five independent Stage-2/Stage-3 runs yield the mean and SD in Table~\ref{tab:retriever-learning}. Soft--Hard and Soft--Marginal mean gaps are 0.7 and 0.3 F1 points; these establish neither superiority nor equivalence. Run-to-run SD measures training variation, whereas paired bootstrap tests quantify test-sample uncertainty for a fixed prediction set.

\noindent\textbf{Deep Dive: Marginal Contribution vs. Absolute Confidence.}
The marginal variant is a stricter utility signal, but negative contributions
from misleading evidence require clipping or rescaling before KL distillation,
which can destabilize optimization. We therefore use absolute soft usefulness
as a simple operational proxy.

To further understand \emph{why} the soft retriever outperforms the original dense retriever, we conducted an in-depth retrieval-level analysis on our primary backbone, Qwen-7B. Since our downstream classifier strictly consumes the top-1 retrieved evidence, we analyzed the \textbf{Top-1 Mechanism-level Matching (CWE Hit Rate)} against the teacher-conditioned \textbf{Top-1 decision utility (U-Hit@1)}.

Table~\ref{tab:retrieval-analysis} further shows that same-CWE matching is not
equivalent to decision utility. VERA lowers CWE Hit but raises U-Hit@1 on both
PrimeVul and SVEN, indicating that useful evidence can cross CWE boundaries and
that retrieval should be optimized for decision utility rather than label
or surface similarity alone.
\begin{table}[htbp]
  \centering
  \caption{Retrieval-level analysis on Qwen-7B. U-Hit@1 measures teacher-conditioned top-1
decision utility.}
  \label{tab:retrieval-analysis}
  % 使用 resizebox 确保表格完美适应单栏宽度
  \resizebox{\columnwidth}{!}{
  \begin{tabular}{l cccc}
    \toprule
    \multirow{2}{*}{\textbf{Retriever Setup}} & \multicolumn{2}{c}{\textbf{PrimeVul}} & \multicolumn{2}{c}{\textbf{SVEN}} \\
    \cmidrule(lr){2-3} \cmidrule(lr){4-5}
    & \textbf{CWE Hit} & \textbf{U-Hit@1} ($\uparrow$) & \textbf{CWE Hit} & \textbf{U-Hit@1} ($\uparrow$) \\
    \midrule
    BM25                 & 0.3162 & 0.7306 & 0.3210 & 0.5904 \\
    Original Dense       & 0.3356 & 0.7500 & 0.3229 & 0.5664 \\
    \textbf{VERA (Soft)} & 0.2523 & \textbf{0.7774} & 0.2804 & \textbf{0.6181} \\
    \bottomrule
  \end{tabular}
  }
\end{table}

\begin{table}[t]
\centering
\caption{Independent human evaluation of top-1 retrieved evidence (\%).}
\label{tab:human-evidence}
\begingroup
\begin{tabular}{lcc}
\toprule
\textbf{Audit} & \textbf{Original Dense} & \textbf{VERA} \\
\midrule
Initial (100 queries)  & 55 & \textbf{63} \\
Expanded (300 queries) & 56 & \textbf{66} \\
\bottomrule
\end{tabular}
\endgroup
\end{table}

\noindent\textbf{Independent Human Evidence Evaluation.}
We assess top-1 evidence from Original Dense and VERA on 100 random queries (50 each from PrimeVul and SVEN), adding 100 per dataset for a 300-query audit while retaining original annotations. Three software-security experts judge each query--evidence pair independently, with retriever identities hidden and presentation order randomized. Annotators require mechanism relevance, query applicability, and correct-decision support to label evidence useful; final labels use majority vote. Table~\ref{tab:human-evidence} reports usefulness rates. In the initial 100-query audit, independent pre-aggregation labels yield Fleiss' $\kappa=0.72$, and classifier and human preferences agree on 53/76 distinguishable comparisons (69.7\%). Human labels are used only for evaluation. These audits support retrieval-quality gains but do not remove classifier bias from Stage-2 supervision or U-Hit@1, a classifier-conditioned diagnostic proxy.

\begin{tcolorbox}[
  colback=gray!8,
  colframe=black,
  arc=3pt,
  boxrule=0.6pt,
  boxsep=0pt,
  left=5pt,
  right=5pt,
  top=3pt,
  bottom=3pt,
  before skip=3pt,
  after skip=3pt
]
\itshape
\noindent\textbf{Answer to RQ3.} Usefulness-aligned retrieval improves average F1 across six settings.
Independent human evaluation supports higher top-1 evidence usefulness,
and Soft has the highest mean F1 over five runs.
\end{tcolorbox}

% \begin{mybox}
% \textbf{Answer to RQ3.} Soft usefulness supervision gives the strongest average
% retriever-learning performance; purified evidence must still be ranked by
% decision usefulness.
% \end{mybox}

\par\smallskip
\noindent\textbf{RQ4: Effect of the decoupled alternating protocol.}
We analyze three aspects: fresh classifier reconstruction, role separation between $D_A$ and $D_B$, and iteration behavior.
\begin{table}[htbp]
  \centering
  \caption{Effect of fresh classifier reconstruction under the final retriever. Original uses an earlier retrieval distribution; Updated retrains from the base checkpoint.}
  \label{tab:fresh-classifier}
  \renewcommand{\arraystretch}{1.15}
  % 使用 resizebox 强制表格适应单栏宽度
  \resizebox{\columnwidth}{!}{
  \begin{tabular}{l cc cc cc}
    \toprule
    \multirow{2}{*}{\textbf{Dataset}} & \multicolumn{2}{c}{\textbf{Qwen-7B}} & \multicolumn{2}{c}{\textbf{Qwen-3B}} & \multicolumn{2}{c}{\textbf{DeepSeek-6.7B}} \\
    \cmidrule(lr){2-3} \cmidrule(lr){4-5} \cmidrule(lr){6-7}
    & \textbf{Original} & \textbf{Updated} & \textbf{Original} & \textbf{Updated} & \textbf{Original} & \textbf{Updated} \\
    \midrule
    PrimeVul   & 0.7979 & \textbf{0.8048} & 0.7975 & \textbf{0.8108} & 0.6933 & \textbf{0.7881} \\
    DiverseVul & 0.6202 & \textbf{0.7059} & 0.6553 & \textbf{0.6734} & 0.6165 & \textbf{0.6601} \\
    \bottomrule
  \end{tabular}
  }
\end{table}

\noindent\textbf{RQ4-a: Fresh classifier reconstruction.}
Table~\ref{tab:fresh-classifier} shows that retraining a fresh classifier under
the final retrieval distribution improves F1 across all six backbone--dataset
pairs, with gains from 0.69 to 9.48 points. Thus, better retrieval requires a classifier trained under the updated context distribution.

\noindent\textbf{RQ4-b: Data disjointness.}
Table~\ref{tab:shared-dataset} shows that removing the separation between $D_A$ and $D_B$ degrades F1 after one
alternating round: from 0.7754 to 0.7424 on PrimeVul and from 0.6581 to 0.6204
on DiverseVul. This supports the confirmation-bias concern that a teacher can
reward evidence matching its seen-data preferences. %Therefore, data disjointness is not a cosmetic design choice, but a practical safeguard against self-reinforcing supervision.

\begin{table}[t]
  \centering
  \caption{Control experiment without data-role separation. The retriever and classifier are both optimized on DiverseVul.}
  \label{tab:shared-dataset}
  \renewcommand{\arraystretch}{1.15}
  \begin{tabular}{l ccc ccc}
    \toprule
    \multirow{2}{*}{\textbf{Round}} & \multicolumn{3}{c}{\textbf{PrimeVul}} & \multicolumn{3}{c}{\textbf{DiverseVul}} \\
    \cmidrule(lr){2-4} \cmidrule(lr){5-7}
    & \textbf{Prec.} & \textbf{Rec.} & \textbf{F1} & \textbf{Prec.} & \textbf{Rec.} & \textbf{F1} \\
    \midrule
    \multicolumn{7}{c}{\textit{Classifier Backbone: Qwen-7B}} \\
    \midrule
    Round 0 & 0.7746 & \textbf{0.7762} & \textbf{0.7754} & 0.6258 & \textbf{0.6939} & \textbf{0.6581} \\
    Round 1 & \textbf{0.8209} & 0.6776 & 0.7424 & \textbf{0.6693} & 0.5782 & 0.6204 \\
    \bottomrule
  \end{tabular}
\end{table}

\begin{figure}[t]
    \centering
    \includegraphics[width=\columnwidth]
        {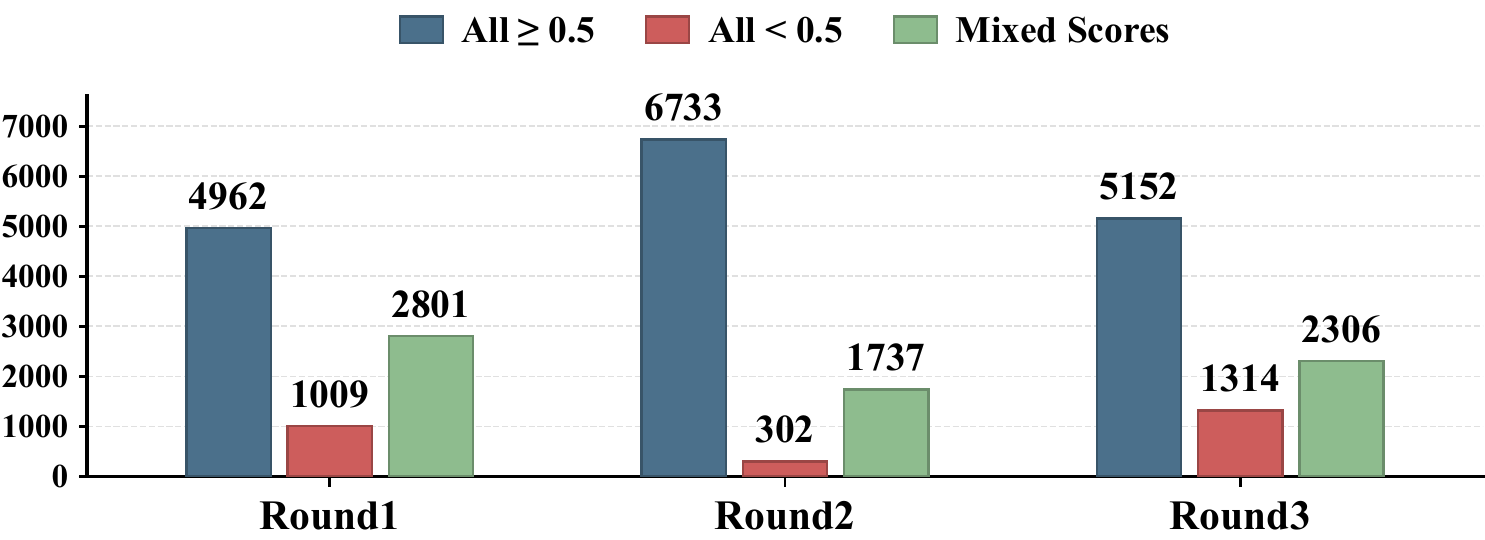}
    \caption{Usefulness-score patterns across rounds ($N=8{,}772$).}
    \label{fig:score-distribution}
\end{figure}

\noindent\textbf{RQ4-c: Iteration behavior and stability.}
Table~\ref{tab:coev-rounds} shows that F1 peaks at Round~1 on both datasets, while Figure~\ref{fig:score-distribution} summarizes usefulness-score patterns across rounds. We therefore use validation-based
early stopping rather than assuming that more alternation is always better.

\begin{tcolorbox}[
  colback=gray!8,
  colframe=black,
  arc=3pt,
  boxrule=0.6pt,
  boxsep=0pt,
  left=5pt,
  right=5pt,
  top=3pt,
  bottom=3pt,
  before skip=3pt,
  after skip=3pt
]
\itshape
\noindent\textbf{Answer to RQ4.} Fresh classifier reconstruction and data-role separation
are beneficial, and only a few alternating rounds help.
\end{tcolorbox}

% \begin{mybox}
% \textbf{Answer to RQ4.} Fresh classifier reconstruction and data-role separation
% are beneficial, and only a few alternating rounds help before teacher signals
% saturate.
% \end{mybox}

% \begin{figure}[t]
%     \centering
%     \includegraphics[width=0.8\linewidth]{Figure/experiment/fig3_round_performe.pdf}
%     \caption{F1 across alternating rounds with Qwen-7B. Gains peak early and then saturate.}
%     \label{fig:coev-rounds}
% \end{figure}
\begin{table}[t]
  \centering
  \caption{F1 across alternating rounds with Qwen-7B. Row maxima are bold.}
  \label{tab:coev-rounds}
  \begingroup
  \small
  \setlength{\tabcolsep}{3pt}
  \renewcommand{\arraystretch}{1.05}
  \begin{tabular*}{\columnwidth}{@{\extracolsep{\fill}}lrrrr@{}}
    \toprule
    \textbf{Dataset} & \textbf{Round 0} & \textbf{Round 1}
      & \textbf{Round 2} & \textbf{Round 3} \\
    \midrule
    PrimeVul & 0.7754 & \textbf{0.8048} & 0.7922 & 0.8016 \\
    DiverseVul & 0.6581 & \textbf{0.7059} & 0.6646 & 0.6730 \\
    \bottomrule
  \end{tabular*}
  \par
  \endgroup
\end{table}

% \begin{figure*}[t]
%     \centering
%     \includegraphics[width=0.8\linewidth]{Figure/experiment/fig4_round_score.pdf}
%     \caption{Usefulness-score distributions across rounds. Later rounds concentrate high-confidence scores, reducing teacher discriminability.}
%     \label{fig:score-distribution}
% \end{figure*}

% \begin{figure}[t]
%     \centering
%     \includegraphics[width=0.72\linewidth]{Figure/experiment/fig5_number_of_queries.pdf}
%     \caption{Stage-1 admission statistics.\rev{The 1,160 historical source functions generate 1,160 Joern queries; 328 valid queries yield 2,068 evidence slices.}}
%     \label{fig:stage1-failures}
% \end{figure}
\section{Threats to Validity}

\noindent\textbf{Internal validity.}
\emph{Evidence-selection bias.}
VERA's Stage~1 admission rule prioritizes evidence purity, but it may bias $\mathcal{K}$ toward localized dependence paths that Joern can validate.  328 of the 1,160 Joern queries generated from historical
source functions (28.3\%) pass Stage~1 verification, yielding
2,068 evidence slices. Vulnerabilities involving cross-function flows, strong aliasing, or complex object lifecycles may therefore be underrepresented. However, Joern validation does not guarantee
semantic completeness, and rejected historical sources may still contain useful evidence. The reported gains do not establish performance when the most useful evidence is discarded. Thus, Stage~1 improves evidence purity rather than providing uniform coverage for all vulnerabilities.
\emph{Teacher-induced bias.}
Stage~2 derives usefulness scores from the current classifier, so the retriever may inherit teacher errors. VERA reduces this risk through ground-truth-conditioned usefulness, disjoint $D_A$/$D_B$, and fresh classifier reconstruction; however, teacher bias may persist. Table~\ref{tab:coev-rounds} shows non-monotonic F1 across rounds, while Figure~\ref{fig:score-distribution} summarizes score patterns.

\noindent\textbf{Construct validity.}
Our primary metrics, Precision, Recall, and F1, measure downstream vulnerability determination rather than retrieval quality itself. RQ3 partially addresses this gap through CWE Hit@1 and U-Hit@1, but these task-specific metrics do not measure exact anchor coverage for every retrieved slice. In addition, classifier-conditioned usefulness is an operational proxy for decision utility and human query--evidence annotations are used only for evaluation.
 Though task-grounded, it is not equivalent to human-labeled relevance.

\noindent\textbf{External validity.}
VERA's knowledge-base construction assumes historical artifacts, including fixing patches, CVE descriptions, and extractable program graphs, so the results should not be generalized to artifact-light or fully black-box settings.
The evaluation covers only function-level C/C++ samples from PrimeVul, DiverseVul, and SVEN, filtered by the same six CWEs.
The final retriever, trained with Qwen-7B as the Stage-2 teacher, transfers across three code LLM backbones; this does not imply optimality across all model families.
U-Hit@1 depends on the fixed teacher's calibration, so we use it only as a diagnostic proxy. Our main empirical claims rely on Precision, Recall, and F1.

\section{Related Work}

\subsection{Vulnerability Detection and Evidence Construction}

Learning-based vulnerability detection mainly improves the detector. Early approaches such as VulDeePecker~\cite{li2018vuldeepecker} and SySeVR~\cite{li2021sysevr} learn from vulnerability-related fragments or slices. Later Transformer and graph encoders, including LineVul~\cite{fu2022linevul}, ReGVD~\cite{nguyen2022regvd}, VulLMGNNs~\cite{liu2025vul}, FUNDED~\cite{wang2020combining}, and GraphCodeBERT~\cite{guo2020graphcodebert}, model lexical, syntactic, and structural information. LLM-based models such as VulLLM~\cite{du2024generalization} add patch-derived or auxiliary supervision~\cite{yang2024security,chang2023vdda,zhang2023cpvd}. These baselines mostly treat vulnerability detection as function-level classification. VERA instead studies how historical vulnerability artifacts should become reusable evidence for a new decision.

RAG-based vulnerability detection adds external context. Vul-RAG~\cite{du2024vul} retrieves knowledge-level root causes and remediation patterns from CVE cases. Snopy~\cite{cao2024snopy} uses vulnerability-fixing changes to reduce vulnerability-irrelevant code before learning vulnerability features, while LLMxCPG~\cite{lekssays2025llmxcpg} combines LLM-generated CPG queries with program slicing to construct vulnerability-focused inputs for subsequent detection. VulnSC~\cite{wu2025enhancing} complements function-level detectors with summaries of called functions to recover inter-procedural semantics. VulInstruct~\cite{zhu2026vulinstruct} instead represents historical vulnerability knowledge as reusable security specifications for root-cause reasoning. VERA differs from these approaches by constructing historical path-validated code slices as retrievable evidence and explicitly learning to rank such evidence by its downstream decision usefulness.

\subsection{Retriever Alignment and Positioning of VERA}

Dense retrieval shows one-hot relevance labels can be too coarse for ranking, and that teacher feedback or soft supervision can preserve richer relevance signals~\cite{karpukhin2020dense,izacard2020distilling,tao2024adam,li2023md2pr}. VERA does not claim novelty in soft-label distillation itself. Its distinction is the supervisory target and its integration into vulnerability detection: the retriever is trained toward evidence usefulness for a vulnerability decision, not lexical closeness, generic semantic similarity, or CWE matching. Combined with path-validated evidence construction and fresh classifier reconstruction, this positions VERA between evidence-purification pipelines and generic retrieval distillation.

\section{Conclusion and Future Work}

VERA constructs path-validated vulnerability evidence, trains a retriever with classifier-conditioned usefulness supervision, and reconstructs the classifier under the updated retrieval distribution. Within the evaluated function-level C/C++ setting across six CWEs, VERA improves F1 across the three datasets; evidence evaluations on PrimeVul and SVEN support improved retrieval alignment. Future work will extend VERA beyond C/C++ and six CWEs and reduce the cost of evidence construction.

\section{Data Availability}
The source code and dataset are publicly available at
\url{https://doi.org/10.6084/m9.figshare.31859047}.
% An anonymous artifact supporting this submission, including the source code and prompt templates, is available at \url{https://anonymous.4open.science/r/VERA-8FFD/}
\bibliographystyle{IEEEtran}
\bibliography{reference.bib}

\end{document}